\documentclass[11pt]{article}

\usepackage[utf8]{inputenc}
\usepackage[T1]{fontenc}
\usepackage{lmodern}
\usepackage[margin=1in]{geometry}
\usepackage{graphicx}
\usepackage{amsmath}
\usepackage{booktabs}
\usepackage{array}
\usepackage{longtable}
\usepackage{siunitx}
\usepackage{xcolor}
\usepackage{authblk}
\usepackage[colorlinks=true, urlcolor=blue, citecolor=blue, linkcolor=blue]{hyperref}
\usepackage[numbers]{natbib}
\usepackage{caption}
\usepackage{microtype}
\usepackage{multirow}
\newcommand{\todo}[1]{\textcolor{red}{[\textbf{TODO:} #1]}}

\title{\bfseries A Harmonized Geospatial Dataset Linking U.S. Transmission Lines and the FERC Electric Utility Annual Report}

\author[1,*]{Youba Nait Belaid}
\author[1] {Rongxin Yin}
\author[1] {Miguel Heleno}
\affil[1]{Lawrence Berkeley National Laboratory, Berkeley, CA 94720, USA}
\affil[*]{Corresponding author: {YoubaNaitBelaid@lbl.gov}}

\date{}

\begin{document}
\maketitle

%==============================================================================
\section*{Abstract}
%  <= 170 words. NO references. NO claims of new scientific findings.
%==============================================================================
The United States high-voltage transmission system is described by two major public data sources that have never been systematically linked at the transmission line level: FERC Form~1, which reports annual financial, cost, and engineering
attributes for individual transmission lines, and EIA Electric Power Transmission Lines layer, which provides geospatial line geometry. Here we present a harmonized, analysis-ready dataset that links these sources for
individual transmission lines. We parsed 31~years (1994--2024) of FERC Form~1 filings from legacy DBF and modern XBRL formats, standardized utility names, substation endpoints, voltages, lengths, and costs, and processed the Energy Information Administration's (EIA) geospatial layer into per-line records. A blocking-and-scoring record-linkage procedure matched FERC records to EIA geometries using substation name similarity, line length, and voltage. Matched records were enriched with conductor physical and electrical specifications and
structure categories. The resulting US Transmission Infrastructure-Level Dataset (TILD) comprises 13{,}084 matched line records across the contiguous United States and 171 utilities (24\% of US transmission miles). Each record combines reported costs, engineering attributes, and geo-referenced geometry, to support grid cost modeling, infrastructure planning, and reliability research.

%==============================================================================
\section*{Background \& Summary}
%  <= 700 words.
%==============================================================================

Utility planning, research and government sectors conduct many grid analyses to plan, operate, and maintain the electric transmission system, which requires various types of data to feed the specific level of modeling in each analysis \cite{cigre_overhead_2017}. For example, transmission expansion studies represent power lines as lumped branches with defined power ratings \cite{ghazal_comprehensive_2026}, while a structure\footnote{\textit{structure} refers to any support where line conductors are attached, including several geometries like poles, towers, or H-Frames. here} mechanical loading analysis necessitates knowledge about more detailed line parameters like individual structure geometry, conductor type/size, and structure-to-structure distance \cite{mcclure_modeling_2003}. 

Detailed infrastructure (e.g. structures and conductors) data is available to utility line designers for their transmission projects, but is hard to access for non-utility stakeholders, especially at regional or national scales to run system-level studies \cite{xiong_modelling_2025}. This is primarily due to utilities being reluctant to share this data, treating it as a Critical Electric Infrastructure Information (CEII) \cite{federal_energy_regulatory_commission_critical_2026}, except for the purpose of regulatory filing like the Federal Energy Regulatory Commission (FERC) Form~1 \cite{federal_energy_regulatory_commission_form_2026}. When infrastructure data is reported, the non-standardized data representations and naming conventions propagate to regulatory filings, rendering \textit{complex} any useful interpretation of the data by industry practitioners or the research community \cite{public_utility_data_liberation_pudl_2026}. Beyond low data quality, the reported information on transmission lines is not exhaustive nor available at sufficient spatial granularity. For example, in the US, the FERC Form~1 provides relatively detailed reporting including structure and conductor information but does not contain location information; in Australia, the Transmission Network Information reporting describes only aggregated statistics of physical assets such as length and capacity per voltage level \cite{australian_energy_regulator_performance_2026}, and in the UK, the Electricity Transmission reporting only provides the asset name and voltage level as aggregated by the regulator \cite{uk_office_of_gas_and_electricity_markets_draft_2026}. Likewise, major attempts to construct infrastructure datasets from public sources cannot be exhaustive, and predominantly focus on geospatial parameters (line path, length, location, etc.) \cite{xiong_modelling_2025, energy_information_administration_us_2026, california_energy_commission_california_2026, commonwealth_of_australia_electricity_2026, transpower_structures_2025}, or resort to synthetic data generation when more parameters are needed \cite{lu_synthetic_2025, birchfield_grid_2017}. Some datasets claim to accumulate engineering and spatial infrastructure parameters, but remain locked behind paywalls and provide limited insights into how it was constructed \cite{hitachi_energy_energy_2026, sp_global_snl_2026, enverus_pr_2026}. 

Finally, a challenging aspects with one-shot datasets is the risk to overlook the continuous changes of infrastructure assets, which regulatory filings can circumvent through their routine cycles, provided that data is well managed to avoid residual issues of redundant entries and conflicting information. Therefore, no single public source provides both infrastructure \emph{engineering} and \emph{spatial} attributes, including the two datasets of interest in this work. The FERC Form~1 is
the authoritative source of utility-reported financial and engineering data for
major transmission lines, but it contains no geospatial geometry and is
distributed in two incompatible historical formats (DBF\footnote{DBF refers to the database file format (.dbf) used to store tabular data in rows and columns.} and XBRL\footnote{XBRL stands for eXtensible Business Reporting Language, which is is an open international standard for exchanging and reporting business and financial data in a structured, machine-readable format.}). The U.S. Energy Information
Administration (EIA) Electric Power Transmission Lines layer, sourced from 
the Homeland Infrastructure Foundation-Level Data (HIFLD), provides geo-referenced line geometry for
the national grid but carries no cost or detailed engineering data. Accurate transmission planning and economic analyses routinely need both, yet linking the two is non-trivial because the datasets
share no common identifier and describe lines with inconsistent names,
directions, voltages, and lengths.

This Data Descriptor presents an end-to-end, reproducible, and open-source, pipeline that
harmonizes and links these sources into a single analysis-ready dataset, the US Transmission Infrastructure-Level Dataset (\textit{TILD}). The
pipeline (i)~parses 31~years of FERC Form~1 transmission records from legacy DBF
archives (1994--2020) and modern XBRL/SQLite filings (2021--2024), reconciling a
utility-identifier scheme that changed from numeric respondent IDs to
alphanumeric Company IDs (CIDs); (ii)~cleans and standardizes utility names, substation
endpoints, operating and design voltages, line lengths, circuit counts, and cost
and expense fields; (iii)~processes the EIA GeoJSON layer into per-line
records with computed geometry-based lengths and assigned states;
(iv)~links FERC records to EIA geometries using a blocking-and-scoring record
linkage procedure that combines substation-name similarity (with
direction-reversal handling), line length, and voltage into a composite
confidence score; and (v)~enriches each matched line with conductor physical and
electrical specifications (e.g., area, diameter, weight, resistance, tensile strength,
thermal properties, and unit costs) and structure material/type
categories.

The released TILD contains 13{,}084 matched transmission line-year records
spanning 1994--2024, covering contiguous US and 171 reporting utilities. Every
matched record combines FERC-reported cost and engineering attributes with
EIA-derived line geometry (100\% of released records carry a coordinate
sequence), and is further annotated with conductor specifications (90.8\% of
records) and structure categories (100.0\% of records). Each match carries a
composite similarity score and a confidence tier (high/medium/low), enabling
users to filter by linkage quality.

To the best of the authors knowledge, this is the first openly released, line-level crosswalk between
FERC Form~1 and the EIA transmission datasets, together with the full,
documented code needed to regenerate and extend it. The dataset lowers the
barrier for research on transmission cost modeling, grid expansion and siting,
resilience and reliability analysis, and techno-economic assessment
of capacity upgrade options, all of which previously required manual,
per-utility record linkage. The complete pipeline is version-controlled and
tested, so the dataset can be re-derived as new FERC filing years and updated
EIA layers become available.

%==============================================================================
\section*{Methods}
%  No word limit. Enough detail to reproduce every processing step.
%==============================================================================

\begin{figure}[h]
    \centering
    \includegraphics[width=1.0\linewidth]{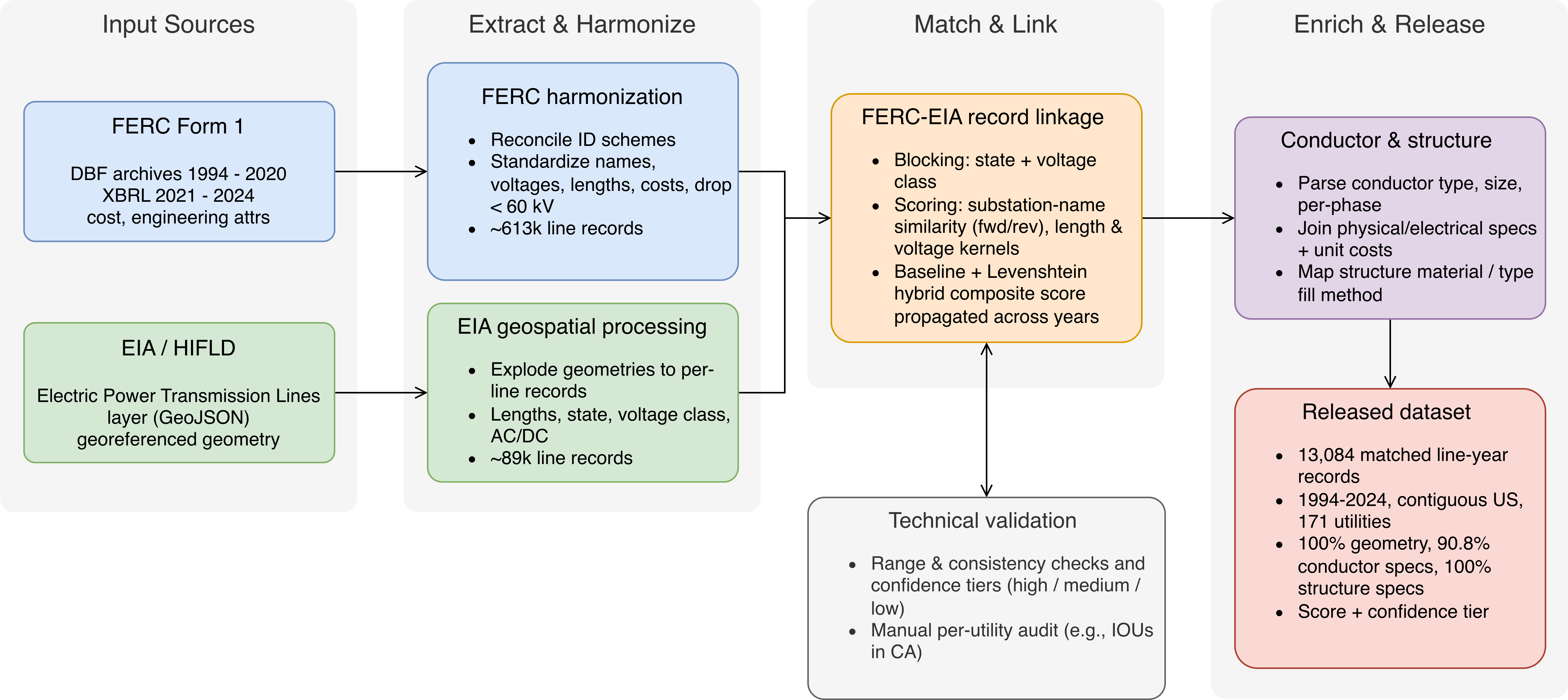}
    \caption {Diagram of the reproducible processing workflow yielding the developed TILD}
    \label{fig:workflow}
\end{figure}

Figure \ref{fig:workflow} provides an overview of the approach used to develop TILD. Four Major steps are highlighted:

\textbf{Input sources:} Schedule~422 filings in FERC Form~1, obtained as DBF
archives for 1994--2020 and as XBRL/SQLite for 2021--2024, provide reported costs
and engineering attributes. EIA Electric Power Transmission Lines
layer provides georeferenced geometry. Curated reference tables supply conductor
physical and electrical properties, unit costs, and support-structure
categories.

\textbf{Extract and harmonize:} FERC processing reconciles the pre- and
post-2021 respondent identifier schemes, standardizes utility names, voltages,
lengths, and costs, and excludes sub-transmission records, yielding
$\approx$613{,}000 line-year\footnote{Line-year records associate a reporting year to each line, capturing possible line updates as years pass.} records. EIA processing explodes multi-segment
geometries into per-line records and derives length, state, voltage
class, and AC/DC type, yielding $\approx$89{,}000 line records.

\textbf{Link:} candidate pairs are blocked on state and voltage class, then
scored on substation-name similarity (both forward and reversed
endpoint orientation) together with length and voltage. A high-precision
baseline and a Levenshtein hybrid are merged into a composite score, which is
propagated across reporting years.

\textbf{Enrich and release:} Power line conductor descriptions are parsed to
type, size, and conductors per phase and joined to physical, electrical, and
unit-cost specifications. Also, support structures are mapped to standardized
material and geometry categories.

\subsection*{Data Sources}
The dataset is derived from two independent public sources
(Table~\ref{tab:sources}). FERC Form~1 transmission records were obtained for
1994--2020 as DBF archives \cite{federal_energy_regulatory_commission_form_2026} and for 2021--2024 as XBRL filings, via the XBRL~US API, from \url{https://ecollection.ferc.gov/api/rssfeed}. The EIA Electric Power Transmission Lines layer was obtained as a GeoJSON file (archived in 2024) \cite{energy_information_administration_us_2026}.
% Mandatory Table 1: dataset / metadata overview
\begin{table}[h]
\centering
\caption{Overview of the input data sources.}
\label{tab:sources}
\small
\begin{tabular}{@{}p{4.1cm}p{2.4cm}p{2.0cm}p{6.2cm}@{}}
\toprule
\textbf{Source} & \textbf{Time Period} & \textbf{Format} & \textbf{Contents} \\
\midrule
FERC Form~1 (DBF) & 1994--2020 & DBF & Utility-reported transmission line
statistics, costs, and engineering attributes \\
FERC Form~1 (XBRL) & 2021--2024 & XBRL / SQLite & Same, modern filing format;
alphanumeric utility CIDs \\
EIA Transmission Lines & 2024 layer & GeoJSON
& Georeferenced line geometry, voltage class, AC/DC type, status \\
Conductor reference table & --- & CSV & Conductor physical/electrical
properties and unit costs \\
Structure reference table & --- & CSV & Support-structure material/type
categorization \\
\bottomrule
\end{tabular}
\end{table}

\subsection*{FERC Form~1 Extraction and Harmonization}
FERC Form~1 is distributed in two incompatible formats across the study period.
For 1994--2020, we read the DBF tables for utility identification (F1\_88),
transmission-line statistics (F1\_74), and lines added during the year (F1\_71),
retaining fourth-quarter records only. For 2021--2024, we parsed the XBRL/SQLite
filings using an open-source FERC XBRL extractor. The two eras use different
respondent-identifier schemes, i.e. numeric IDs (0--999) before 2021 and
alphanumeric CIDs (\texttt{C\#\#\#\#\#\#}) afterward, with temporary RIDs during
the 2020--2021 transition, which we reconciled by associating to each utility both 
a legacy \texttt{old\_id} and a modern \texttt{new\_id}.

Different columns were cleaned to simplify and standardize their values: utility legal names (case-folding, punctuation and
suffix normalization), substation endpoint names, operating and designed
voltages (kV), line lengths (miles), circuit counts, and cost/expense fields
(land, construction, total cost, operating, maintenance, rent, and total
expenses, in USD). Lines below 60~kV (distribution rather than transmission)
were excluded, line lengths were bounded to physically plausible values, and
each line was assigned an EIA-compatible operating voltage class
(Table~\ref{tab:voltage}). Because the 2021+ XBRL ``states of operations'' field
was found to be corrupt, canonical states of operation were derived from the
pre-2021 historical records. The harmonized FERC statistics table contains
$\sim$613{,}000 line-year records across 24 fields at the end of this step.

\begin{table}[htbp]
\centering
\caption{Operating voltage classes.}
\label{tab:voltage}
\small
\begin{tabular}{@{}ll@{}}
\toprule
\textbf{Voltage class label} & \textbf{Operating voltage range} \\
\midrule
\texttt{UNDER 100}      & 11--99 kV \\
\texttt{100-161}        & 100--161 kV \\
\texttt{161-220}        & 162--219 kV \\
\texttt{220-287}        & 220--287 kV \\
\texttt{287-735}        & 288--734 kV (except 345, 500) \\
\texttt{345}            & exactly 345 kV \\
\texttt{500}            & exactly 500 kV \\
\texttt{735 AND ABOVE}  & $\geq$ 735 kV \\
\bottomrule
\end{tabular}
\end{table}

\subsection*{EIA Data Geospatial Processing}
The EIA layer was processed into one record per transmission line
segment. From each (Multi)LineString geometry we extracted the full coordinate
sequence and the endpoint pair, and computed line length by summing haversine
distances between consecutive vertices. Records were assigned a two-letter state
code, an operating voltage and voltage class, an AC/DC and overhead/underground
type, and an in-service status flag. The processed EIA table contains
$\sim$89{,}000 line records after a set of filters (e.g., drop lines < 60 kV, 
underground, not-in-service lines).

\subsection*{FERC--EIA Record Linkage}
Because the two datasets share no common key, we linked them with a
blocking-and-scoring record-linkage procedure. \emph{Blocking} restricts
candidate pairs to those sharing a state and a compatible voltage class,
reducing the $\sim$$10^{10}$ possible pairs to a tractable set (14,505,191 candidate pairs). For each
candidate pair we computed six features: four substation-name string
similarities (origin $\nu_{1}$ and destination $\nu_{2}$, evaluated in both forward [FERC origin--EIA origin, FERC destination--EIA destination] and reversed
line direction [FERC origin--EIA destination, FERC destination--EIA origin] to handle inconsistent endpoint ordering) and two numeric
similarities (line length $\gamma_{\ell}$ and voltage $\gamma_{v}$, scored with Gaussian kernels). For a candidate pair $(i,j)$, these features are combined into a weighted composite score in $[0,1]$, as expressed in Equation \ref{eq:composite}.
\begin{equation}
S_{ij}\;=\;\max_{r\,\in\,\{\mathrm{fwd},\,\mathrm{rev}\}}
\left(w_{1}\,\nu^{(r)}_{1} + w_{2}\,\nu^{(r)}_{2}\right)
\;+\;w_{\ell}\,\gamma_{\ell}\;+\;w_{v}\,\gamma_{v},
\label{eq:composite}
\end{equation}
Because $\gamma_{\ell}$ and $\gamma_{v}$ are invariant to endpoint order, the maximum
acts only on the name terms. $x_{\mathrm{F}}$ and $x_{\mathrm{E}}$ for the value of attribute $x$ as recorded by FERC and by EIA respectively---where $x=\ell$ denotes line length in miles and $x=v$ denotes operating voltage in kV.
\begin{equation}
\gamma_{x}\;=\;
\begin{cases}
\rho, & \text{if } x_{\mathrm{FERC}} \text{ or } x_{\mathrm{EIA}} \text{ is missing},\\[3pt]
\exp\!\left[-\dfrac{1}{2}\left(\dfrac{\lvert x_{\mathrm{F}}-x_{\mathrm{E}}\rvert}{\sigma_{x}}\right)^
{\!2}\right],
& \text{otherwise},
\end{cases}
\qquad x\in\{\ell,\,v\},
\label{eq:kernel}
\end{equation}
with bandwidths $\sigma_{\ell}=15$~miles and $\sigma_{v}=10$~kV. Each name
similarity is evaluated on cleaned substation strings $a$ (FERC) and $b$ (EIA)
as
\begin{equation}
\nu(a,b)\;=\;
\begin{cases}
\rho, & \text{if } a \text{ or } b \text{ is empty},\\[3pt]
1, & \text{if } \mathrm{JW}(a,b)\;\geq\;\tau,\\[3pt]
\mathrm{Lev}(a,b), & \text{otherwise},
\end{cases}
\label{eq:name}
\end{equation}
where $\mathrm{JW}$ is the Jaro--Winkler similarity, $\mathrm{Lev}$ the
length-normalized Levenshtein similarity, and $\tau=0.80$ the agreement
threshold. The weights $w_{1}=w_{2}=0.30$ and
$w_{\ell}=w_{v}=0.20$ sum to unity and every feature lies in $[0,1]$, so
$S_{ij}\in[0,1]$.

Substation-name matching relied on two established string-similarity measures.
The Jaro--Winkler similarity is based on an edit-distance measure that scores a
pair of strings from the number and order of characters they share within a
sliding match window, and boosts the score for strings that agree on a common
prefix; it is well suited to short proper nouns such as substation names. The
Levenshtein (edit) distance instead counts the minimum number of
single-character insertions, deletions, and substitutions required to transform
one string into the other, normalized by string length to yield a similarity in
$[0,1]$; it is more tolerant of interior character differences, abbreviations,
and coverage-learning. Jaro--Winkler tends to reward shared prefixes and thus
favors precision, whereas normalized Levenshtein is more forgiving of larger
edits and thus favors coverage, motivating their combined use below. In this work,
we evaluated three name-similarity strategies: a Jaro--Winkler baseline, a
blended-similarity ``improved'' variant, and a Jaro--Winkler/Levenshtein hybrid.
The released dataset merges the high-precision baseline with the
higher-coverage Levenshtein hybrid: baseline matches are retained where
available and the hybrid supplies additional matches, with a
\texttt{matched\_method} field recording the source of each match. Matches were
retained above a score threshold, and near-tied secondary candidates were kept
to preserve legitimate alternative geometries. Because FERC lines recur
annually, an accepted match on the anchor year was propagated to all reporting
years of the same line using a stable key of utility, origin substation,
destination substation, and voltage class. Each released record carries its
composite score and a discrete confidence tier: high ($S_{ij}\geq0.80$),
medium ($0.65\leq S_{ij}<0.80$), and low ($0.60\leq S_{ij}<0.65$).

\subsection*{Conductor and Structure Enrichment}

\paragraph{Reference databases.} Enrichment draws on two curated reference
tables released with the dataset. The \emph{conductor reference table} provides,
for each conductor type/size combination, geometric and electrical
properties---cross-sectional area (kcmil), overall diameter, unit weight, rated
tensile strength, DC resistance and resistance at low (\SI{25}{\celsius}) and
high (\SI{75}{\celsius}) temperature, elastic modulus, and coefficient of
thermal expansion---together with unit costs (conductor, installation, and
accessories, in \$/kft). It merges two populations: 65 field-measured rows
covering ACSR and ACSS at seven strandings each, and 355 rows compiled from
manufacturer conductor catalogs spanning eight types (ACSR, ACSR/AW, ACSS,
ACSS/AW, ACSS/TW, AAC, AAAC-6201, ACAR). The \emph{structure reference table}
maps each distinct free-text FERC supporting-structure string to a standardized
material, geometry, and optional specialty, each with a matching-confidence label.

\paragraph{Parsing \texttt{conductor\_infos}.} The free-text FERC
\texttt{conductor\_infos} field (e.g., ``2-795 KCMIL ACSR 26/7'') was parsed
into three fields: a canonical conductor type, a standardized size
(\texttt{size\_awg\_kcmil}), and the number of conductors per phase. Type
recognition matches the most specific pattern first and normalizes historical
spellings and trapezoidal conductor variants to canonical families (e.g., \texttt{AACSR}
and \texttt{ACSR/T} $\rightarrow$ ACSR; \texttt{AAAC} $\rightarrow$ AAAC-6201).
Size parsing distinguishes kcmil values from AWG gauges (including fractional
gauges such as 4/0) and strips stranding tokens (e.g., 26/7) and leading
circuit-count or twist-pair prefixes so they are not mistaken for the size. The
conductors-per-phase count is inferred both from explicit markers---``(2)'',
``2*'', ``2x'', ``[2]'', ``N-'', ``T2'', ``TP''---and from configuration
keywords (SINGLE, BUNDLED, PARALLEL, TWIN/DOUBLE, TRIPLE, QUAD), each assigned a
confidence tier (high/medium/low). When a string lists several conductors, the
smallest (binding) conductor determines the joined size. Where a valid size was
resolved but no type keyword was present, the type defaults to ACSR (the most
common type in the matched data) and the row is flagged.

\paragraph{Filling conductor specifications.} Parsed (type, size) keys were
left-joined to the conductor reference table in two passes: a normalized exact
join, followed by a fuzzy nearest-size join within a $\pm 2\%$ tolerance for
residual near-misses; where a key matched multiple reference rows, the
field-measured row was preferred. The reference table itself was built by
(i)~filling the blank engineering columns of the legacy catalog rows from
digitized manufacturer resistance/ampacity/strength tables under documented unit
conventions and temperature assumptions; (ii)~estimating elastic modulus and
thermal-expansion values for strandings absent from the measured rows via a
rule-of-mixtures composite model keyed on steel-area fraction; (iii)~filling
unit costs through a four-tier interpolation cascade (exact type+size+code word,
type+size mean, within-type area interpolation, and cross-type area
interpolation); and (iv)~appending physics- and regression-derived rows for
missing type/size combinations. Every value carries a
\texttt{fill\_method} (and \texttt{data\_source}) audit flag distinguishing
measured, catalog-filled, interpolated, and expanded values, so users can
restrict analyses to measured data.

\paragraph{Parsing and filling improvements.} Several refinements were made to
raise parse accuracy and join coverage: normalization of thousands separators
mistyped inside sizes (``1,590'' $\rightarrow$
1590); correction of implausibly large sizes arising from $\times 1000$ scale
errors and dropped decimals (``795000'' $\rightarrow$ 795; ``10335''
$\rightarrow$ 1033.5); the $\pm 2\%$ fuzzy size join (e.g., 336 $\rightarrow$
336.4~kcmil); recovery of sizes hidden behind count markers, multiplier factors,
and multi-conductor or slash-separated lists (``666*2'' $\rightarrow$ 666;
``954/795/477'' $\rightarrow$ 477, binding on the smallest conductor); repair of
mis-parses that had produced a spurious ``2 AWG'' from a leading count or
twist-pair prefix; addition of small odd-gauge AWG ACSR rows (3, 5, 9, 10, 17
AWG) generated by the same physics/regression method; standardization of
placeholder code words to an \texttt{UNLISTED} convention; and validation of
each joined conductor \texttt{code} string against the parsed size to reject
stale reference joins. Corrections were applied from a curated issues list to
the specific flagged records only, leaving all other rows untouched.

\paragraph{Structure categorization.} The free-text \texttt{supporting\_structure} field
was mapped to the structure reference table on the normalized structure string,
yielding standardized \texttt{structure\_material}, \texttt{structure\_geometry},
and \texttt{structure\_specialty} columns plus a
\texttt{structure\_matching\_confidence} label; where a string mapped to
multiple candidate categories, the highest-confidence categorization was
retained.

%==============================================================================
\section*{Data Records}
%  What the dataset contains, where it is hosted, file inventory, key fields.
%  Do NOT put summary statistics here (they belong in Technical Validation).
%==============================================================================
The dataset is deposited at the Open Energy Data Initiative (OpenEI,
\texttt{data.openei.org}) [\url{https://data.openei.org/submissions/8742}].
The primary released file is the analysis-ready matched table
\texttt{ferc\_eia\_transmission\_lines\_public.csv}, one row per matched
transmission line (54 columns). Intermediate, independently useful products are also available to the public: the harmonized FERC statistics table, the processed EIA line table, and the conductor and structure reference tables.

\begin{table}[htbp]
\centering
\caption{Representative fields in the released matched dataset (full definitions
in the deposited data dictionary).}
\label{tab:schema}
\small
\begin{tabular}{@{}p{4.6cm}p{2.0cm}p{7.0cm}@{}}
\toprule
\textbf{Field} & \textbf{Provenance} & \textbf{Description} \\
\midrule
\texttt{GlobalID} & EIA & EIA line identifier (unique key) \\
\texttt{report\_year} & FERC & Reporting year (1994--2024) \\
\texttt{confidence\_tier} & Match & Linkage confidence: high / medium / low \\
\texttt{respondent\_legal\_name\_ferc} / \texttt{\_eia} & FERC / EIA &
Standardized reporting-utility and matched-geometry owner names \\
\texttt{substation\_from\_ferc} / \texttt{substation\_to\_ferc} & FERC & Line
endpoint substations \\
\texttt{operating\_voltage\_ferc} & FERC & Operating voltage (kV) \\
\texttt{designed\_length} / \texttt{total\_length\_ferc} & FERC & Reported line
length (miles) \\
\texttt{states\_of\_operations} & FERC & State(s) of operation \\
\texttt{total\_cost} / \texttt{total\_expenses} & FERC & Capital cost and annual
expenses (USD) \\
\texttt{linestring\_coord} / \texttt{coordinates} & EIA & Coordinate sequence
and endpoint pair \\
\texttt{total\_length} & EIA & Geometry-derived length (miles) \\
\texttt{state} & EIA & Two-letter state code \\
\texttt{type} / \texttt{size\_awg\_kcmil} & Conductor & Parsed conductor type and
size \\
\texttt{conductors\_per\_phase} & Conductor & Conductors per phase (bundle count) \\
\texttt{area\_kcmil}, \texttt{res\_dc\_ohm\_per\_mile} \dots & Conductor & Conductor
physical / electrical properties \\
\texttt{cost\_dol\_per\_kft} & Conductor & Conductor unit cost \\
\texttt{conductor\_spec\_source} & Conductor & Spec source: measured / catalog /
modeled \\
\texttt{structure\_material} / \texttt{structure\_geometry} & Structure &
Standardized support-structure category \\
\bottomrule
\end{tabular}
\end{table}

\paragraph{Complete table.} Each record joins FERC-reported cost and engineering attributes, EIA-derived
line geometry, and conductor and support-structure specifications, together with a linkage confidence tier. Representative fields are summarized in
Table~\ref{tab:schema}, where the deposited data dictionary defines every column.
Geometry is stored as an explicit longitude-latitude coordinate sequence
(\texttt{linestring\_coord}) plus the pair of endpoints (\texttt{coordinates}), so no GIS software is required to use the data. Each matched line is identified by its EIA \texttt{GlobalID} and FERC \texttt{report\_year}. The reporting utility name (\texttt{respondent legal name ferc}) and the EIA owner of the matched geometry (\texttt{respondent legal name eia}) are both provided so that cross-utility boundary matches remain transparent. Every match carries a \texttt{confidence\_tier} (high / medium / low) for filtering by linkage quality, and every conductor row has a \texttt{conductor\_spec\_source} flag distinguishing measured, catalog, and modeled specifications. Files are UTF-8 CSV, while coordinate and state-list fields are quoted to preserve embedded commas

\paragraph{Simplified table.} Five attributes exist in both sources:
the utility name, the 2 endpoint substations, the operating voltage, and the
total transmission line length. The complete table carries both FERC/EIA representation for each of these attributes, whereas the simplified table resolves each representation pair into one standard column
(\texttt{respondent\_legal\_name}, \texttt{substation\_from},
\texttt{substation\_to}, \texttt{operating\_voltage\_kv},
\texttt{total\_length\_mi}). The simplified table omits the FERC cost/expense fields, length components, the raw unparsed conductor and structure description strings.
This also ignores the conductor specification-source
flag, and the utility-level \texttt{states\_of\_operations} field, whose values
record a respondent's whole operating footprint rather than the location of the
line. The parsed conductor and structure attributes, the EIA geometry, and the
line-level EIA \texttt{state} are retained in full.

%==============================================================================
\section*{Technical Validation}
\begin{figure}[htbp]
\centering
\includegraphics[width=\textwidth]{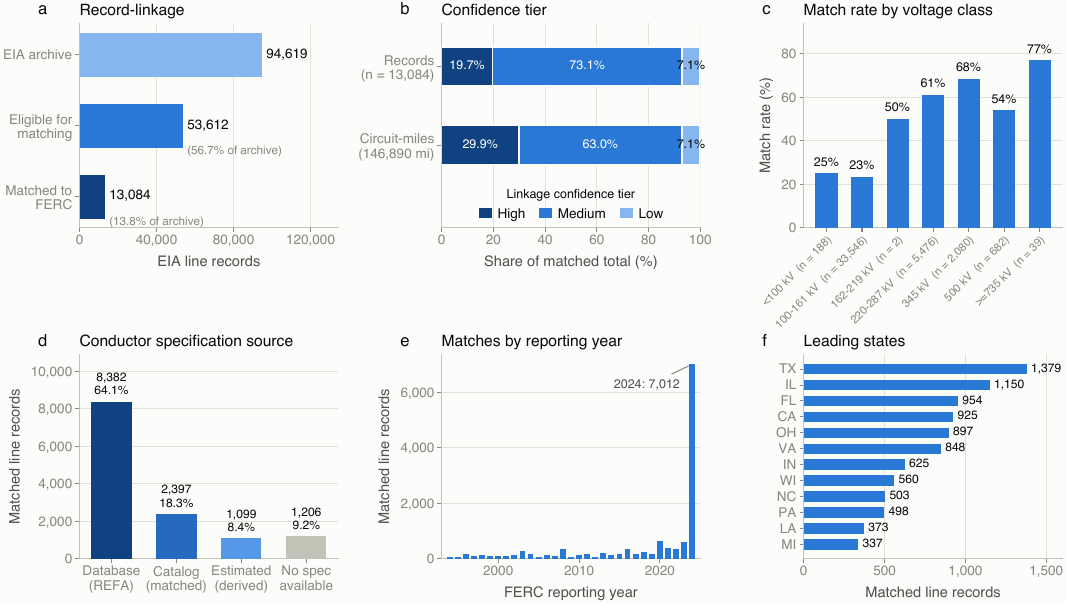}
\caption{\textbf{FERC--EIA record-linkage outcomes for the released TILD.}
(\textbf{a}) Line record linkage from the raw EIA transmission-line archive through
the eligibility filters to the released matched set.
(\textbf{b}) Matched line records by linkage confidence tier, by
record count and by circuit-miles. High-confidence matches are longer than
average, supplying 19.7\% of records but 29.9\% of miles.
(\textbf{c}) Match rate by operating voltage class, as the share of eligible EIA
lines matched; the eligible pool $n$ is given beneath each class, so that rates
computed over very small pools (the 162--219~kV class holds two eligible lines)
are not over-read.
(\textbf{d}) Conductor specifications: database (REFA database at \url{refa.lbl.gov}),
matched to a catalog entry, estimated from first principles and regression, or
unavailable.
(\textbf{e}) Matched records by FERC reporting year. The 2024 concentration
follows from that year serving as the anchor for record linkage.
(\textbf{f}) The twelve states with the most matched records, of 49 represented.
All values are computed from the released files.}
\label{fig:matching}
\end{figure}

%  Evidence that the data are of high quality: coverage, accuracy, checks.
%==============================================================================
\paragraph{Coverage.} The released dataset contains 13{,}084 matched transmission line
records spanning 1994--2024, covering 49 states and 171 reporting utilities. All
released records (100\%) carry EIA-derived geometry and a standardized support-structure category; 90.8\% additionally carry
conductor specifications. Records span all transmission voltage levels, dominated by the 100--161~kV (7{,}868 records), 220--287~kV (3{,}347), 345~kV (1{,}422), and
500~kV (369) classes. Figure~\ref{fig:matching} summarizes the linkage outcome.
Of the 94{,}619 features in the EIA transmission-line archive, 53{,}612 are
eligible for matching once sub-transmission ($\leq$69~kV), underground, DC, and
out-of-service records are excluded. The released set therefore represents
24.4\% of eligible EIA line records and 13.8\% of the raw archive. Because
matching succeeds preferentially on longer, higher-voltage lines, the matched
set accounts for a substantially larger share of the network by length than by
record count: its 146{,}890 circuit-miles are 24.8\% of the 591{,}465 miles in
the archive. Match rate rises monotonically with voltage above 161~kV, from
23\% in the 100--161~kV class to 61\% at 220--287~kV and 77\% at
$\geq$735~kV (Figure~\ref{fig:matching}c), reflecting more consistent line
naming in both sources at high and extra-high voltages.

\paragraph{Linkage quality.} Every released match carries a confidence tier
derived from its composite similarity score: 2{,}580 records are
high-confidence, 9{,}570 medium-confidence, and 934 low-confidence, allowing users to trade coverage
against precision. Tier composition differs by record count and by length
(Figure~\ref{fig:matching}b): high-confidence matches carry 43{,}894 of the
146{,}890 matched circuit-miles. The Jaro--Winkler/Levenshtein hybrid contributes 11{,}428
records and the high-precision baseline 1{,}656. The hybrid matching approach was designed to
preserve all baseline, high-confidence, pairs while extending coverage with a
regression rate below 0.3\% against the baseline on validation utilities.

\paragraph{Manual case validation.} Linkage quality was audited on three
individually inspected investor-owned utility service territories spanning a
range of matching difficulty: Pacific Gas and Electric (PG\&E; 3{,}173 FERC
records, a well-attributed EIA footprint), Southern California Edison (SCE;
2{,}054 FERC records, a sparse EIA footprint of only 172 named records), and San
Diego Gas \& Electric (SDG\&E; 921 FERC records). For each utility we compared
matched substation names, voltages, and lengths against the underlying FERC
filings and EIA geometry, and quantified coverage and mean confidence
(Table~\ref{tab:usecase}). Mean match confidence for the released
baseline+hybrid linkage was high and stable across utilities---79.0\% (PG\&E),
78.4\% (SCE), and 76.9\% (SDG\&E)---and the hybrid step preserved every
baseline high-confidence ($\geq$90\%) pair while adding coverage with a
regression rate at or below 0.3\%. Residual non-matches are attributable to genuine EIA
data sparsity (SCE and SDG\&E carry few named EIA records) rather than scoring
error, establishing an interpretable lower bound on achievable coverage.

\begin{table}[htbp]
\centering
\caption{Manual per-utility validation of linkage quality across three investor-owned utilities for the released
TILD}
\label{tab:usecase}
\small
\begin{tabular}{@{}lrrrr@{}}
\toprule
\textbf{Utility} & \textbf{FERC records} & \textbf{Named EIA records}
& \textbf{Matched} & \textbf{Mean confidence}  \\
\midrule
PG\&E  & 3{,}173 & 2{,}233 & 635 & 79.0\%  \\
SCE    & 2{,}054 & 172     & 125 & 78.4\%  \\
SDG\&E & 921     & 232     & 52  & 76.9\%  \\
\bottomrule
\end{tabular}
\end{table}

\paragraph{Range and consistency checks.} Voltages and line lengths were bounded
to physically plausible ranges, with sub-transmission ($<$60~kV) and non-overhead
records being excluded, and conductor \texttt{code} strings validated against
parsed sizes to reject stale reference joins. Lengths from coordinate distances were
cross-checked against FERC-reported lengths as an independent consistency signal.

%==============================================================================
\section*{Use Case}
%  Use of dataset for REFA tool analysis.
%==============================================================================

TILD can be used to support various grid studies, including capacity upgrade planning, where evaluating technical limits of transmission lines like capacity ratings, sag, and resistive losses is critical to understand the overall performance of existing or future lines. These technical limits of transmission lines are not readily available to grid planners, but TILD contains initial parameters to conduct needed calculations. The procedure uses a TILD record to deduce design parameters, which are inserted into implementations of standard ampacity, sag, and losses calculations \cite{cigre_overhead_2017, ieee_standard_2023, cigre_sag-tension_2007}. 
\begin{enumerate}

    \item Parameters of the selected line from TILD for this case study are summarized in Table \ref{tab_line_params}. The Number of Circuits and Number of Conductors-per-Bundle are most relevant for ampacity and losses calculations where considering multiple circuits or conductors-per-phase leads to aggregated values at the line level. Sag calculations are applied per single conductor.
    \begin{table}[h]
    \caption{Parameter summary of the selected line record from TILD}
    \label{tab_line_params}
    \small
    \centering
    \begin{tabular}{|l|l|lll}
    \cline{1-2} \cline{4-5}
    \multicolumn{1}{|c|}{\textbf{Parameter}} & \multicolumn{1}{c|}{\textbf{Value}} & \multicolumn{1}{l|}{} & \multicolumn{1}{c|}{\textbf{Parameter}} & \multicolumn{1}{c|}{\textbf{Value}} \\ \cline{1-2} \cline{4-5} 
    \textbf{line\_id} & 10 & \multicolumn{1}{l|}{} & \multicolumn{1}{l|}{\textbf{number\_of\_circuits}} & \multicolumn{1}{l|}{1} \\ \cline{1-2} \cline{4-5} 
    \textbf{substation\_from} & linton & \multicolumn{1}{l|}{} & \multicolumn{1}{l|}{\textbf{conductors\_per\_phase}} & \multicolumn{1}{l|}{1} \\ \cline{1-2} \cline{4-5} 
    \textbf{substation\_to} & buckingham & \multicolumn{1}{l|}{} & \multicolumn{1}{l|}{\textbf{conductor\_infos}} & \multicolumn{1}{l|}{795 MCM ACSR} \\ \cline{1-2} \cline{4-5} 
    \textbf{coordinates} & \begin{tabular}[c]{@{}l@{}}{[}{[}-74.93, 40.24{]}, \\ {[}-75.06, 40.28{]}{]}\end{tabular} & \multicolumn{1}{l|}{} & \multicolumn{1}{l|}{\textbf{structure\_material}} & \multicolumn{1}{l|}{Steel} \\ \cline{1-2} \cline{4-5} 
    \textbf{length (mile)} & 8.14 & \multicolumn{1}{l|}{} & \multicolumn{1}{l|}{\textbf{structure\_geometry}} & \multicolumn{1}{l|}{Lattice Tower} \\ \cline{1-2} \cline{4-5} 
    \textbf{operating\_voltage (kv)} & 230 &  &  &  \\ \cline{1-2}
    \end{tabular}
    \end{table}

    \item Conductor type and code parameters (inherited from FERC Form 1 entries) are merged in TILD with physical and electrical conductor specifications, which are sourced from publicly available datasheets as detailed in earlier sections. These parameters are reported in Table \ref{tab_line_conductor}.
    \begin{table}[h]
    \caption{Conductor parameters of the selected line record from TILD}
    \label{tab_line_conductor}
    \small
    \centering
    \begin{tabular}{|l|l|l|l|l|}
    \cline{1-2} \cline{4-5}
    \multicolumn{1}{|c|}{\textbf{Parameter}} & \multicolumn{1}{c|}{\textbf{Value}} & \textbf{} & \multicolumn{1}{c|}{\textbf{Parameter}} & \multicolumn{1}{c|}{\textbf{Value}} \\ \cline{1-2} \cline{4-5} 
    \textbf{code} & 795.0\_DRAKE &  & \textbf{weight\_n\_per\_m} & 15.96 \\ \cline{1-2} \cline{4-5} 
    \textbf{type} & ACSR &  & \textbf{conductor\_rts\_kn} & 140.24 \\ \cline{1-2} \cline{4-5} 
    \textbf{cost\_dol\_per\_km} & 5613.5 &  & \textbf{temp\_low\_c} & 25 \\ \cline{1-2} \cline{4-5} 
    \textbf{installation\_dol\_per\_km} & 7739.5 &  & \textbf{temp\_high\_c} & 75 \\ \cline{1-2} \cline{4-5} 
    \textbf{accessories\_dol\_per\_km} & 862.9 &  & \textbf{max\_temperature\_c} & 100 \\ \cline{1-2} \cline{4-5} 
    \textbf{area\_mm2} & 468.0 &  & \textbf{elastic\_modulus\_gpa} & 75.5 \\ \cline{1-2} \cline{4-5} 
    \textbf{diameter} & 28 &  & \textbf{coeff\_thermal\_expan\_per\_c} & 1.92e-05 \\ \cline{1-2} \cline{4-5} 
    \end{tabular}
    \end{table}

    Emissivity and Solar Absorptivity are parameters of the conductor, which are not reported or deduced in TILD, because they evolve significantly from the moment of conductor installation to many years after. These are typically measured by asset owners or estimated based on industry recommendations \cite{cigre_guide_2006}. Emissivity is set to 0.5 and solar absorptivity to 0.6.

    \item The line's geographical location is a key parameter to deduce or estimate most environment parameters and additional line parameters. Used parameters are given in Table \ref{tab_line_env}.
    \begin{table}[]
    \caption{Environment and additional line parameters}
    \label{tab_line_env}
    \centering
    \small
    \begin{tabular}{|l|l|l|l|l|l|}
    \hline
    \textbf{Parameter} & \textbf{Value} & \textbf{Parameter} & \textbf{Value} & \textbf{Parameter} & \textbf{Value} \\ \hline
    Wind Speed & 3.29 (m/s) & Ambient Temp. & 32.8$^\circ$ & Average Span & 254.1 m \\ \hline
    Wind Angle & 70$^\circ$ & Day of year & 229$^{th}$ & Max Span & 311.8m \\ \hline
    Azimuth & 69$^\circ$ & Hour & 13 & \multirow{2}{*}{\begin{tabular}[c]{@{}l@{}}Calculated\\ Length \end{tabular}} & \multirow{2}{*}{\begin{tabular}[c]{@{}l@{}}13.1 km \\ (8.14 miles)\end{tabular}} \\ \cline{1-4}
    Loading & NESC 250B Heavy & Elevation & 93 m &  &  \\ \hline
    \end{tabular}
    \end{table}
    
    \begin{itemize}
        \item Total Length, Maximum Span, Average Span: A span corresponds to each segment of a line for which we have coordinates. We use the coordinates of each line in TILD to calculate the length of each segment (span) and the total length. We observe that calculated spans are sometimes not realistic (e.g. span = 5000 meters, or span = 4 meters). Therefore, we use EIA data to calculate the median span value for each voltage level (50th percentile), then multiply by 1.3 to get estimated maximum spans. Finally, we only consider spans less than the maximum span to deduce average span of the considered line.
        \item Elevation: The mean location of the line is used to query the elevation from a dedicated API (e.g. \url{api.open-elevation.com}).
    
        \item Azimuth Angle: This is the line angle relative to North, taking a value between 0° and 90°. We calculate this angle by using the start and end coordinates of the line to find the angle relative to North.
    
        \item Wind Speed, Wind Angle, Ambient Temperature, Date, Hour: These parameters are not independent \cite{cigre_guide_2006}, meaning that the co-incident worst-case conditions are not when each parameter takes the worst value, but rather when the combination of parameters yields the worst performance (lower ampacity, more sag, etc.) \cite{ieee_standard_2023}. Using the line geo-location in TILD, these parameters can be fetched from a public API (\url{https://archive-api.open-meteo.com/v1/archive}) for the period 2023-01-01 to 2025-12-31 with an hourly sampling rate, then a condition can be set to select the worst case parameters \cite{cigre_guide_2006}.
        
        \item Wind/Ice Loading: This is specific to sag calculations. The line location is used to find the loading profile that applies based on NESC specifications.
        
    \end{itemize}

    \item Ampacity, sag, and resistive losses are reported in Table \ref{tab_line_results}. Resistive line losses are calculated considering a peak current of 1500 A and a load factor of 0.6.
    \begin{table}[h]
    \caption{Ampacity, sag, losses, and cost results for the selected line record from TILD}
    \label{tab_line_results}
    \centering
    \small
    \begin{tabular}{|l|l|l|l|l|}
    \hline
    \multicolumn{1}{|c|}{\textbf{Ampacity (A)}} & \multicolumn{1}{c|}{\textbf{\begin{tabular}[c]{@{}c@{}}Sag at Peak \\ Current (m)\end{tabular}}} & \textbf{\begin{tabular}[c]{@{}l@{}}Sag at NESC \\ Loading (m)\end{tabular}} & \textbf{\begin{tabular}[c]{@{}l@{}}Resistive Losses \\ (MWh/mile)\end{tabular}} & \textbf{\begin{tabular}[c]{@{}l@{}}Estimated Rebuild \\ Cost (\$)\end{tabular}} \\ \hline
    1568 & 10 & 10.3 & 3792.09 & 4,502,628 \\ \hline
    \end{tabular}
    \end{table}

    \item Table \ref{tab_line_conductor} also reports estimated costs for a potential rebuild of the entire line, calculated based on average span, line length, and per-unit conductor and structure costs. Example conductor per-unit costs are included in TILD, while structure per-unit costs can be assigned based on utility data or publicly available costs (set here to \$ 83,000 based on \cite{miso_transmission_2023}).
    
\end{enumerate}

%==============================================================================
\section*{Usage Notes}
%==============================================================================
Users should select records by \texttt{confidence\_tier} according to their
precision needs: high-confidence records for accuracy-critical work, and the
full set for maximum coverage. Cost and expense fields are as-reported nominal
USD and should be inflation-adjusted for cross-year comparison. FERC lengths
(as-reported) and EIA lengths (geometry-derived) are both provided and may
differ; the pair is useful as a consistency check. Because a matched line
recurs across reporting years, users performing per-line (not per-line-year)
analysis should deduplicate on the propagation key. Conductor and structure
specifications include interpolated values flagged by \texttt{fill\_method};
users requiring only measured values should filter on it. Geometry is provided
as plain coordinate lists and can be loaded directly into GeoPandas, PostGIS,
or QGIS.

%==============================================================================
\section*{Code Availability}
%==============================================================================
The complete extraction, cleaning, record-linkage, and enrichment pipeline is
openly available at \todo{Code will be shared soon.} \todo{repository URL} (\todo{archived release DOI}). The code
is written in Python (\(\geq\)3.10), version-controlled, and covered by an
automated test suite. Documentation for every stage (FERC ETL, EIA processing,
matching methodology, and conductor/structure enrichment) is included. Running
the orchestration scripts regenerates all released files from the raw sources;
exact package versions are pinned in \texttt{requirements.txt}.

%==============================================================================
% Acknowledgements / Author Contributions / Competing Interests
%==============================================================================
\section*{Acknowledgments}
This work was funded by the U.S. Department of Energy, Office of Electricity, under contract
CPS~\#~41536, project ``Reconductoring Economic and Financial Analysis Tool.''

\section*{Author contributions}
Youba Nait Belaid: designed the pipeline, wrote the code and performed data validation, and prepared initial paper draft; Rongxin Yin: designed the pipeline, wrote the code and performed data validation, and prepared initial paper draft; Miguel Heleno: designed the workflow, reviewed the dataset, supervised the work, and reviewed initial paper draft. All authors reviewed the final manuscript.

\section*{Competing interests}
The authors declare no competing interests.

%==============================================================================
% Tables
%==============================================================================
\clearpage

%==============================================================================
% References + Data Citations
%==============================================================================
\clearpage
\bibliographystyle{unsrtnat}
\bibliography{refs}

\end{document}